\documentclass[aps,prl,reprint,superscriptaddress,longbibliography]{revtex4-2}

\usepackage{amsmath,amssymb,bm,graphicx,xcolor,hyperref,soul,mathtools,ulem}
\hypersetup{colorlinks=true,citecolor=blue,urlcolor=blue,linkcolor=blue}
\graphicspath{{figures/}}
\usepackage{orcidlink}
\newcommand{\avg}[1]{\left\langle #1\right\rangle}

\newcommand{\paperfigure}[2][]{%
  \IfFileExists{figures/#2}{\includegraphics[#1]{#2}}{%
    \fbox{\parbox[c][0.24\textheight][c]{0.94\textwidth}{\centering Figure file unavailable to the single-file compiler}}}}

\begin{document}

\title{Experimental observation of single-trajectory speed limits}

\author{Gabriel \surname{Amaro}}
\affiliation{Laboratório de Pinças Ópticas H. Moysés Nussenzveig (LPO-HMN), Instituto de Fisica, Universidade Federal do Rio de Janeiro, Caixa Postal 68528, Rio de Janeiro, RJ, 21941-972, Brazil}
\author{Marcel \surname{Alentejo}}
\affiliation{Laboratório de Pinças Ópticas H. Moysés Nussenzveig (LPO-HMN), Instituto de Fisica, Universidade Federal do Rio de Janeiro, Caixa Postal 68528, Rio de Janeiro, RJ, 21941-972, Brazil}
\author{Pedro \surname{B.~Melo}\,\orcidlink{0000-0002-3726-761X}}
\affiliation{Departamento de F\'isica, Pontif\'icia Universidade Cat\'olica do Rio de Janeiro, 22452-970, Rio de Janeiro, RJ, Brazil}
\author{Pedro \surname{V.~Paraguass\'u}\,\orcidlink{0000-0003-2334-5688}}
\affiliation{Departamento de F\'isica, Pontif\'icia Universidade Cat\'olica do Rio de Janeiro, 22452-970, Rio de Janeiro, RJ, Brazil}
\author{Gláuber \surname{R.~S.~Araújo}\,\orcidlink{0000-0002-5478-9006}}
\affiliation{Instituto de Biofísica Carlos Chagas Filho, Rio de Janeiro, Rio de Janeiro 21941-901, Brazil}
\author{Welles \surname{A.~M.~Morgado}\,\orcidlink{0000-0002-9690-6258}}
\affiliation{Departamento de F\'isica, Pontif\'icia Universidade Cat\'olica do Rio de Janeiro, 22452-970, Rio de Janeiro, RJ, Brazil}
\author{Diney \surname{S. Ether Jr.}\,\orcidlink{0000-0001-6047-5022}}
\email{ether@if.ufrj.br}
\affiliation{Laboratório de Pinças Ópticas H. Moysés Nussenzveig (LPO-HMN), Instituto de Fisica, Universidade Federal do Rio de Janeiro, Caixa Postal 68528, Rio de Janeiro, RJ, 21941-972, Brazil}


\begin{abstract}
Thermodynamic time-information speed limits constrain the evolution of probability distributions and observables, whereas mesoscopic processes unfold one fluctuating trajectory at a time. Here we experimentally estimate temporal stochastic Fisher information along individual trajectories of a periodically driven colloidal particle in an optical trap. From this estimation, we determine stochastic lengths, actions, and single-trajectory speed limits. Although the ensemble bounds are nearly saturated in the analyzed time windows, individual bounds are substantially looser, with broadly distributed tightness. This difference reflects temporal fluctuations of the information speed, which lead to nonuniform accumulation of stochastic length along individual trajectories. Our measurements make trajectory-resolved information geometry experimentally accessible, thus being a tool to quantify the degree of dynamical atypicality of a trajectory.
\end{abstract}

\maketitle

\textit{Introduction.--} Thermodynamic time-information uncertainty relations impose constraints on the evolution of observables, such as entropy production, dissipated energy, dynamical activity, transport cost, or information-geometric length \cite{Shiraishi2018,VoVuHasegawa2020,Nicholson2020,VuSaito2023}. Those bounds, which are also named speed limits, also limit how fast underlying neighbouring non-equilibrium probability distributions in a statistical manifold become distinguishable, being the squared of Fisher information (FI) with time as the control parameter the corresponding speed \cite{Crooks2007,Ito2018, Sky2018,ItoDechant2020}. Experiments have tested such finite-time bounds in Brownian and trapped-ion systems \cite{Rosales2020,Yan2022,Pires2023,Oikawa2025}, and, in overdamped systems, optimal transport relates probability distributions to minimum dissipation and optimal driving protocols \cite{Aurell2011,NakazatoIto2021,VuHasegawa2021,Sabbagh2024}. However, all developments are on the ensemble level, whereas every experimental repetition produces a fluctuating trajectory. How much does a speed limit for a probability distribution inform about time constraints in a single noisy realization?

On mesoscopic scales thermodynamic quantities such as work, heat, and entropy production acquire a random character and fluctuate between repetitions of the same operation~\cite{Wang2002,Seifert2005,Klages2013,Ciliberto17,Tietz2006,Barros2024,terlizzi24}. Likewise, an ensemble bound alone does not determine how statistical length is accumulated along individual stochastic trajectories, nor how atypical realizations contribute to the ensemble evolution. Addressing this question requires a local quantity that can be evaluated along the states actually visited by each trajectory while remaining anchored to the evolving ensemble distribution.


Stochastic Fisher information (SFI)---the squared rate of change of the log probability density evaluated along a trajectory~\cite{Melo2025a,Melo2025b,Melo2025c}---provides precisely such a quantity. Like its ensemble counterpart, the SFI admits a geometric interpretation and quantifies the dynamical atypicality of a stochastic trajectory---that is, how strongly an individual realization samples the low-probability tails of the evolving distribution $p(x,t)$ as it changes in time. Building on this concept, the corresponding stochastic length, stochastic action, and hierarchy of single-trajectory and ensemble bounds were established theoretically in Ref.~\cite{Melo2025c}. In this work, we estimate these quantities from an optical tweezers experiment and determine their distributions across individual trajectories. We find that the estimated ensemble bound is nearly saturated in two time windows, whereas typical single-run bounds remain farther from saturation. Our measurements also resolve how individual stochastic actions contribute unequally to the ensemble thermodynamic action.

\textit{Information geometry along a realization.--}
Considering a position probability density $p(x,t)$ at time $t$, the temporal SFI and temporal Fisher information (FI) are defined as \cite{Melo2025c}
\begin{equation}
\begin{aligned}
\iota_{x}(t)&\equiv\left.\left(\frac{\partial \ln p(x,t)}{\partial t} \right)^2\right|_{x=x(t)},\quad \mathcal I(t)=\avg{\iota_x(t)}.
\label{eq:iotaI}
\end{aligned}
\end{equation}
In the above expressions, the partial time derivative of the natural logarithm of the probability distribution $p(x,t)$ with respect to the control parameter (time) is computed at fixed $x$ and then evaluated along the instantaneous stochastic position $x(t)$ of the particle. As a result,  $\iota_x(t)$ depends on $t$ in two different ways: (i) explicitly through the deterministic time evolution of $p(x,t)$ and its moments; (ii) implicitly through  the stochastic trajectory $x(t)$. The angle brackets $\langle\dots\rangle$ denote an ensemble average over all positions $x$ with probability density $p(x,t)$ over realizations of the same protocol.

Let $x_i(t)$ denote the position in the $i-$th trajectory. In a time window $[t_0,t_0+\tau]$, the information speed, the stochastic length and action are given respectively by
\begin{equation}
 \begin{aligned}
  v_i(t)&=\sqrt{\iota_{x_i}(t)}\,,\\
\ell_i\equiv&\int\,d\ell=\int_{t_0}^{t_0+\tau}\!dt~v_{i}(t)=\tau\overline{v_{i}}\,,\\
 j_i\equiv&\int_{t_0}^{t_0+\tau}\!dt~v^{2}_{i}(t)=\tau\overline{v^{2}_{i}}\,,
 \end{aligned}
 \label{eq:path_geometry}
\end{equation}
where $d\ell^{2}\equiv\iota_{x_{i}}(t)dt^{2}$ is the stochastic metric or stochastic line element along a stochastic trajectory, and the overbar denotes the time average $\overline{f} \equiv \frac{1}{\tau}\int_{t_0}^{t_0+\tau} dt\,f(t)$. The stochastic length $\ell_i$ records the accumulated information speed over the time window $\tau$, whereas the stochastic action $j_i$, resembling a classical action \cite{Nivaldo18}, register the buildup of the squared of the information speed. $v_i(t)$, $\ell_i$, and $j_i$ are information-geometric quantities.

%
%
%
%
%

The central object of this work is the single-trajectory speed limit. Over an elapsed time $\tau$, the Cauchy--Schwarz inequality gives~\cite{Melo2025c}
\begin{equation}
\tau \geq \frac{\ell_i^2}{j_i}\,,
\label{eq:path_bound}
\end{equation}
which can be rewritten as
\begin{equation}
R_i \leq 1\,,
\label{eq:tightnessi}
\end{equation}
where, using Eqs.~(\ref{eq:path_geometry}), the dimensionless bound tightness is defined as
\begin{equation}
R_i \equiv \frac{\ell_i^2}{\tau j_i} = \frac{(\overline{v_i})^2}{\overline{v_i^2}}\,,
\label{eq:Ri2}
\end{equation}
with $v_i(t) \equiv \sqrt{\iota_i(t)}$ and the overbar denoting a time average over $\tau$. Equations~\eqref{eq:path_bound} and~\eqref{eq:tightnessi} bound the ratio $\ell_i^2/j_i$ from above by the duration $\tau$: physically, they set a minimum elapsed time required for an individual trajectory to accumulate a given stochastic length $\ell_i$---a measure of its integrated dynamical atypicality---for a fixed stochastic action $j_i$. This speed-limit bound holds for any square-integrable stochastic speed $v_i(t)$.


At the ensemble level~\cite{Crooks2007,SivakCrooks2012}, the thermodynamic speed, length, action, speed limit, and dimensionless bound tightness are
\begin{gather}
v(t)=\sqrt{\mathcal{I}(t)}\,,\qquad
\mathcal{L}=\int_{t_0}^{t_0+\tau}\!dt\,v(t)=\tau\overline{v}\,, \nonumber\\
\mathcal{J}=\int_{t_0}^{t_0+\tau}\!dt\,v^2(t)=\tau\overline{v^2}\,, \nonumber\\
\tau \ge \frac{\mathcal{L}^2}{\mathcal{J}}\,,\qquad
R\equiv\frac{\mathcal{L}^2}{\tau\mathcal{J}}=\frac{(\overline{v})^2}{\overline{v^2}}\,.
\label{eq:ensemble}
\end{gather}
Because the FI averages the squared stochastic speed at each instant, $\mathcal{I}(t)=\langle v_i^2(t)\rangle$, it does not specify how high- and low-speed events are connected in time along a single realization. A nearly uniform ensemble speed $v(t)$ can therefore coexist with strong temporal fluctuations of the stochastic speed along individual trajectories.

\begin{figure*}[t]
 \centering
 \paperfigure[width=.75\textwidth]{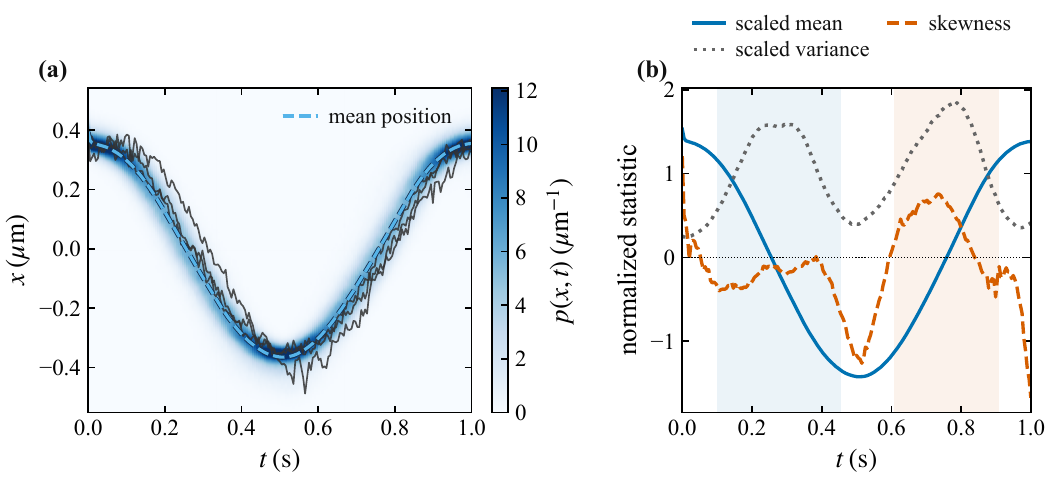}
 \caption{Recorded Brownian dynamics. (a) Position probability density $p(x,t)$ built from all available trajectories, together with three representative trajectories (thin dark lines) and the mean position (cyan line). Darker blue indicates higher probability density. (b) Scaled mean position, scaled variance, and skewness. For display, the mean is centered and divided by its temporal standard deviation, while the variance is divided by its time average. Shaded regions indicate the analysis windows $W_1$ and $W_2$.}
 \label{fig:dynamics}
\end{figure*}

\textit{Experiment --}
We confine a polystyrene sphere of radius $a=\left(2.17\pm0.03\right)\,\mu\mathrm{m}$ in water near a coverslip using an optical tweezers, with apparatus as in Ref. \cite{Luna2024}. A piezoelectric stage translates the surrounding chamber sinusoidally, with amplitude $40\,\mu\mathrm{m}$ and frequency $1\,\mathrm{Hz}$. The particle undergoes noisy, periodically driven Brownian motion relative to the trap center.

An effective overdamped description of the driven coordinate
$x(t)$ is given by 
\begin{equation}
 \gamma\dot{x}(t)=-k x(t)+F(t)+\xi(t),
 \label{eq:langevin}
\end{equation}
where $k$ is the trap stiffness, $\gamma$ is the drag coefficient, $F(t)$ is the stage-induced force, and $\xi(t)$ is the thermal force. 


After excluding records affected by acquisition-timing mismatches, the processed dataset contains $9797$ stochastic trajectories, each spanning one drive period and sampled at $\nu_s = 198\,\mathrm{fps}$. Figure~\ref{fig:dynamics} (a) shows the evolving position density together representative trajectories, and Figure~\ref{fig:dynamics}(b) shows normalized moments up to the skewness of $p(x,t)$ varying in time. We analyze two windows, $W_1$ ($0.10~\text{s} \leq t \leq 0.45 ~\text{s}$) and $W_2$ ($0.61~\text{s} \leq t \leq 0.91 ~\text{s}$), on the descending and ascending branches of the mean motion, respectively, avoiding the record boundaries and central turning region.

We estimate the empirical position probability density at each recorded time, with sampling interval $\Delta t_s=1/\nu_{s}=5\,\mathrm{ms}$, by binning the measured positions across all trajectories into spatial bins of width $\approx3\,\mathrm{nm}$. The corresponding SFI is then evaluated along individual trajectories. For the Gaussian estimation, the mean and variance are obtained from the same full data set at each time, and the resulting SFI is evaluated at the same measured positions. Ensemble and trajectory-level quantities are compared using the same set of trajectories within each analysis window. Details of the apparatus, calibration, preprocessing, window definitions, and density construction are given in the Supplementary Material.

\begin{figure*}[t]
 \centering
 \paperfigure[width=.75\textwidth]{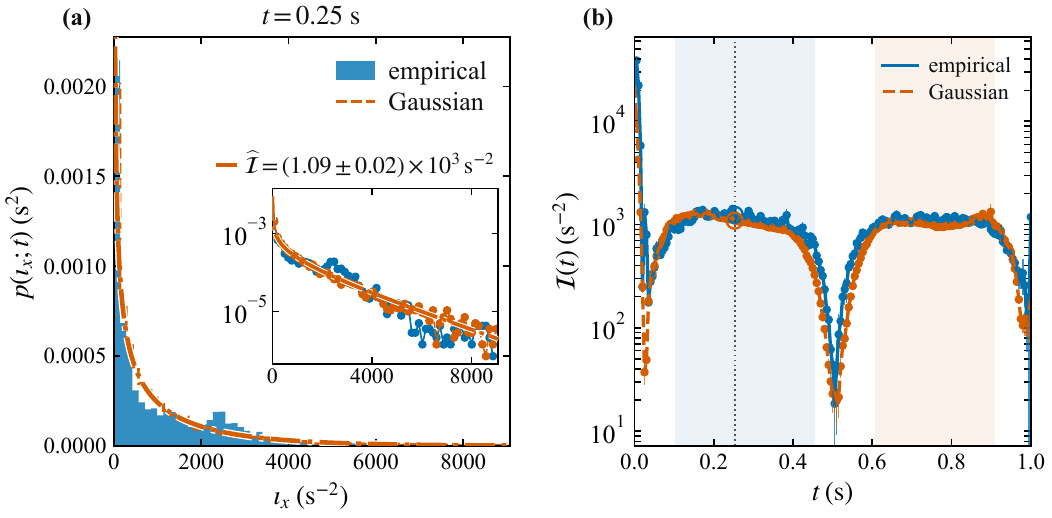}
 \caption{Stochastic Fisher information and its ensemble average. (a) Probability density $p(\iota_x;t)$ at $t=0.25\,\mathrm{s}$, obtained from the empirical (blue histogram) and Gaussian (orange dashed line) models of $p(x,t)$. The Gaussian model uses the estimated mean and variance at each time. The inset shows the same distributions with a logarithmic vertical axis. The orange dash-dotted curve, shown in both plots, is a maximum-likelihood fit of the Gaussian SFI to a scaled $\chi^2$ distribution with one degree of freedom, giving $\widehat{\mathcal{I}}(0.25~{\rm s})= \left(1.09\pm0.02\right)\times10^3\,\mathrm{s}^{-2}$ for the Fisher Information at $t=0.25~{\mathrm{s}}$. (b) Temporal Fisher information Eq.~\eqref{eq:iotaI}, obtained by averaging the SFI over trajectories at each time. Error bars show one statistical standard uncertainty from $1000$ trajectory resamples, recalculating both SFI estimates. The dotted vertical line and open circles mark the time and corresponding averages selected in (a). Both results use all available trajectories. Shaded regions indicate $W_1$ and $W_2$.}
 \label{fig:SFI}
\end{figure*}
\textit{SFI, Fisher information, ensemble and single-trajectory speed limits --}  Figure~\ref{fig:SFI} connects the SFI to its ensemble counterpart. At $t=0.25\,\mathrm{s}$ within $W_1$, the probability distribution $p(\iota_x;t)$ differs between the empirical estimation and the Gaussian model of $p(x,t)$ constructed from the estimated mean and variance at each recorded time [Fig.~\ref{fig:SFI}(a)]. Averaging the SFI over trajectories gives the temporal FI [Fig.~\ref{fig:SFI}(b)]. Since the FI is the first moment of $p(\iota_x;t)$, it is sensitive to the probabilities assigned to large $\iota_x$.

Fitting the Gaussian SFI values to a scaled $\chi^2$ distribution with one degree of freedom gives $\mathcal{I}_{\mathrm{data}}=1/\Lambda_{\mathrm{fit}} =(1.09\pm0.02)\times10^3\,\mathrm{s}^{-2}$ at $t=0.25\,\mathrm{s}$, where $\Lambda_{\mathrm{fit}}$ is the fitting parameter. Reported uncertainty corresponds to one standard deviation estimated by bootstrapping, where complete trajectories are resampled with replacement and the corresponding SFI is recalculated for each resample. Under maximum-likelihood estimation, the mean of the fitted distribution equals the sample average of the Gaussian SFI by construction. The fit therefore characterizes the fluctuations of the Gaussian SFI around its mean. By contrast, the FI curves in Fig.~2(b) are computed directly from trajectory averages,giving an empirical estimate of $\mathcal{I}(0.25\,\mathrm{s}) =(1.25\pm0.07)\times10^3\,\mathrm{s}^{-2}$, approximately $15\%$ higher when compared to $\mathcal{I}_{\mathrm{data}}$.

\begin{figure*}[t]
 \centering
     \paperfigure[width=.75\textwidth]{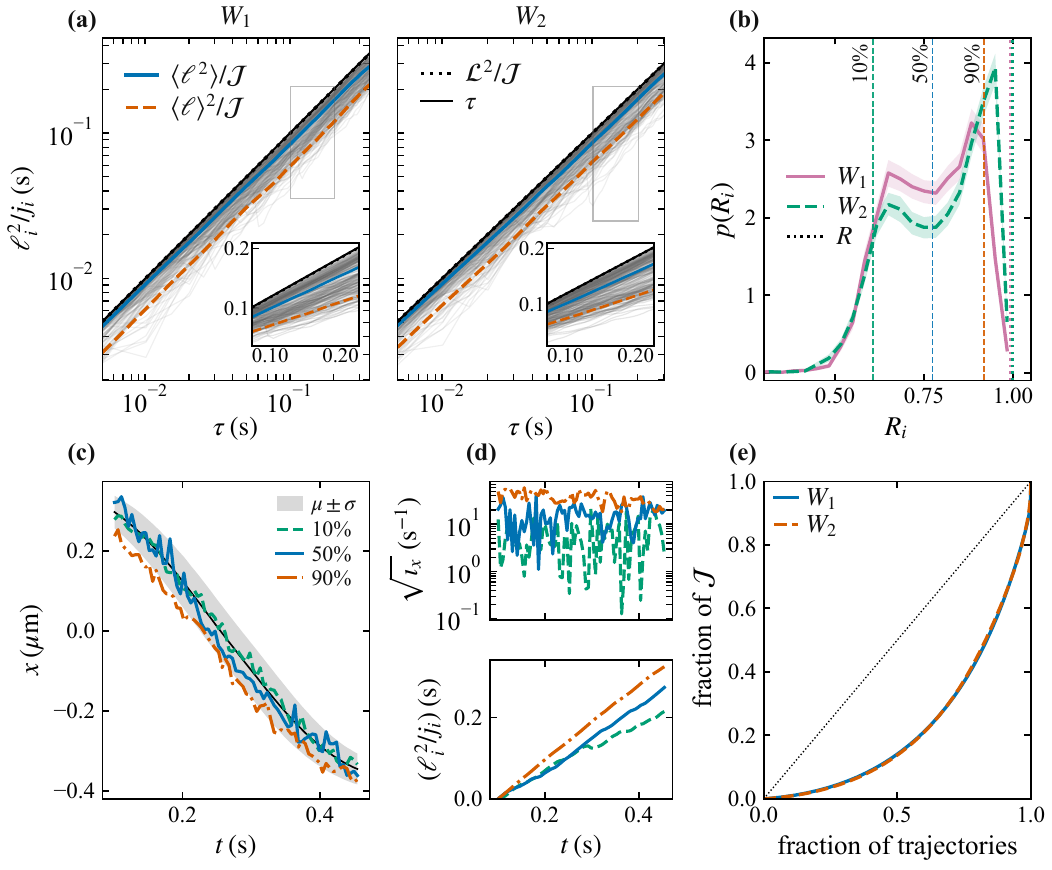}
     \caption{Single-trajectory speed limits and dimensionless bound tightness. Ensemble averages and distributions use all $9797$ trajectories. (a) Accumulated individual bounds $\ell_i^2/j_i$ (thin gray lines; $200$ trajectories shown) and averaged bounds (legend) in $W_1$ (left) and $W_2$ (right), satisfying the hierarchy of Ref.~\cite{Melo2025c}. Integrals start at the beginning of each window; the solid black line represents the elapsed time $\tau$. Insets magnify $\tau\simeq0.10$--$0.20\,\mathrm{s}$. (b) Probability density $p(R_i)$ of dimensionless bound tightness Eq.~\eqref{eq:tightnessi}. A value $R_i=1$ corresponds to a saturated bound. Dotted vertical lines indicate the corresponding dimensionless ensemble bound tightness $R$,  Eq.~\eqref{eq:ensemble}, $R=0.99\pm 0.01$ for both $W_{1}$ and $W_2$. Dashed vertical lines mark the $R_i$ values of the trajectories shown in (c,d). Shaded bands show pointwise $95\%$ bootstrap intervals from $500$ trajectory resamples, without recalculating the SFI. (c) Trajectories selected nearest the $10$th, $50$th, and $90$th percentiles (cumulative probabilities) of $R_i$ in $W_1$: approximately $10\%$, $50\%$, and $90\%$ of trajectories have smaller $R_i$, respectively. The mean position and its one-standard-deviation band are also shown. (d) Information speeds (upper panel) and accumulated individual bounds (lower panel) for the trajectories in (c), integrated from the beginning of $W_1$. (e) Cumulative fraction of $\mathcal{J}$ contributed by trajectories ordered by increasing $j_i$. The dotted diagonal represents equal contributions. The fractions of $\mathcal{J}$ contributed by $1\%$ of trajectories with largest $j_i$ in each window are $11.9\%$ for $W_1$ and $11.0\%$ for $W_2$.}
 \label{fig:speed-limits}
\end{figure*}

Figure~\ref{fig:speed-limits}(a) compares the single-trajectory bounds $\ell_i^2/j_i$ Eq.~\eqref{eq:path_bound} and the hierarchy of averaged bounds $\langle\ell^2\rangle/\mathcal{J}$, $\langle\ell\rangle^2/\mathcal{J}$, and $\mathcal{L}^2/\mathcal{J}$ Eq.~\eqref{eq:ensemble} with the elapsed time $\tau$ in $W_1$ and $W_2$. Figure~\ref{fig:speed-limits}(b) shows the nearly saturated ensemble bound tightness $R$, Eq.~\eqref{eq:ensemble}, coexisting with broad distributions of single-trajectory bound tightness $R_{i}$, Eq.~\eqref{eq:tightnessi}, represented by the probability densities $p(R_{i})$ evaluated at $W_{1}$ and $W_{2}$. The shaded bands represent 95\% bootstrap confidence intervals for $p(R_i)$, obtained by resampling complete trajectories without recalculating the SFI and taking the central 95\% of the resulting densities in each bin (see Supplementary Material).

To illustrate this variability, Figs.~\ref{fig:speed-limits}(c) and \ref{fig:speed-limits}(d) display representative trajectories selected nearest the 10th, 50th (median), and 90th percentiles (cumulative probabilities) of $R_i$ in $W_1$, corresponding to $R_i \approx 0.61$, $0.77$, and $0.92$, respectively.


Figure~\ref{fig:speed-limits}(e) further shows how the stochastic actions $j_i$ contribute to the thermodynamic action $\mathcal{J}$. The cumulative curves depart from the diagonal of equal contributions: the $1\%$ of trajectories with the largest $j_i$ contributes $11.9\%$ and $11.0\%$ of $\mathcal{J}$ in $W_1$ and $W_2$, respectively. Thus, individual trajectories differ both in how uniformly their stochastic length accumulates and in how much they contribute to the thermodynamic action.

\textit{Discussion.--} Single-trajectory geometric quantities [Eqs.~(\ref{eq:path_geometry})] provide a natural way to quantify trajectory atypicality---that is, the extent to which an individual realization explores the low-probability tails of the evolving distribution $p(x,t)$. As shown in Fig.~\ref{fig:SFI}(a), the SFI distribution peaks near zero, meaning that typical realizations remain close to the ensemble mean and accumulate small SFI values. Conversely, rare trajectories, according to Fig.~\ref{fig:SFI}(a) again, that undergo large deviations from the average position [Fig.~\ref{fig:speed-limits}(c)] generate large instantaneous SFI (squared stochastic speed) and consequently accumulate a larger stochastic length [Fig.~\ref{fig:speed-limits}(d)]. Crucially, because the SFI combines spatial excursions with the rate at which $p(x,t)$ evolves in time, it captures dynamical atypicality rather than static distance from the mean alone. Together with the accumulated length, the SFI thus directly quantifies how atypical a given realization is along the protocol.

Despite the fact that Fisher Information in [Fig.~\ref{fig:SFI}(b)] quantifies the statistical distinguishability of neighboring probability distributions and can constrain response and thermodynamic cost under suitable dynamical assumptions \cite{ItoDechant2020,NishiyamaHasegawa2026,GhosalGreen2025}, it is an ensemble quantity. As a result, it does not inform about individual single trajectory features such as the atypicality previously discussed. For instance, a Gaussian distribution translating at constant speed with fixed width has constant temporal Fisher information, while the information speed fluctuates along individual Brownian trajectories. Thus, constant ensemble information speed does not imply uniform accumulation of stochastic length in each run.

The same single-trajectory versus ensemble features also manifest themselves in the dimensionless bound tightness: as seen in Fig.~\ref{fig:speed-limits}(b), the value of $R$ does not determine $R_i$ for individual trajectories, since $R_i$ depends on how uniformly the stochastic length is accumulated in time. Resolving both quantities thus distinguishes the ensemble temporal speed limit from the single-trajectory ones, which depend on temporal fluctuations within each run. Indeed, rewriting Eq.~(\ref{eq:Ri2}) as
\begin{equation}
R_i = \frac{1}{1 + \left[\mathrm{SD}(v_i)/\overline{v_i}\right]^2}\,,
\end{equation}
where $\left[\mathrm{SD}(v_i)\right]^2 \equiv \overline{\left(v_i - \overline{v_i}\right)^2}$ is the temporal variance of $v_i(t)$ and $\overline{v_i}$ is its temporal mean, we see from Figs.~\ref{fig:speed-limits}(c) and \ref{fig:speed-limits}(d) that a lower $R_i$ reflects a larger relative fluctuation (temporal coefficient of variation) $\mathrm{SD}(v_i)/\overline{v_i}$ and, consequently, a less uniform stochastic speed and less uniform accumulation of stochastic length. Conversely, a higher $R_i$ indicates smaller temporal fluctuations of $v_i(t)$ relative to its time average and a more tightly saturated individual bound. In particular, within the constant-width Gaussian approximation (see Supplementary material), the instantaneous stochastic speed is given by $v_i(t) = \sqrt{\iota_{x_{i}}(t)}=(|\dot{\mu}(t)|/\sigma^2)|x_i(t)-\mu(t)|$; trajectories that remain far from the ensemble mean therefore avoid frequent crossings of $\mu(t)$---where $v_i(t)$ drops to zero---and experience smaller relative fluctuations in $v_i(t)$, yielding a higher, more saturated $R_i$.

Individual realizations generally do not contribute equally to the corresponding ensemble-averaged geometric quantities. For example, Fig.~\ref{fig:speed-limits}(e) shows that the single-trajectory stochastic actions $j_i$ contribute unequally to the thermodynamic action $\mathcal{J} = \langle j_i \rangle$ (see the Supplementary Material). As trajectories are progressively included in the average in order of increasing $j_i$, the cumulative estimate converges gradually toward $\mathcal{J}$, with the top 1\% of realizations---those with the largest $j_i$---accounting for 11.9\% and 11.0\% of $\mathcal{J}$ in $W_1$ and $W_2$, respectively.

This distinction between the ensemble and the single realizations also clarifies the thermodynamic scope of the measurement. Whereas Wasserstein geometry connects probability transport to its minimum dissipation cost for specified overdamped dynamics \cite{Aurell2011,NakazatoIto2021,VuHasegawa2021,VuSaito2023,Sabbagh2024}, the stochastic action measured here is defined through the temporal SFI. Its estimation therefore does not by itself provide a measurement of heat, work, or entropy production. Establishing these connections in the present experiment requires additional dynamical information, including mobility and probability currents, together with an assessment of memory effects where relevant. 

Finally, its worthwhile to mention that, because our analysis starts from the measured position distribution rather than a prescribed equation of motion, the empirical estimation requires neither Gaussian marginals nor Markovian dynamics. Non-Gaussian fluctuations and hydrodynamic memory can therefore influence the measured trajectory statistics without invalidating the geometric construction. This generality does not, however, remove the dependence of the estimates on finite sampling, preprocessing, and density reconstruction.

\textit{Conclusions.--}
We have experimentally estimated temporal stochastic Fisher information along individual Brownian trajectories of an optically trapped particle and determined the corresponding stochastic lengths, actions, and speed-limits. In the analyzed time windows, nearly saturated ensemble bounds coexist with fluctuating information speeds and broad distributions of single-trajectory dimensionless bound tightness. Thus, saturation at the ensemble level does not imply uniform accumulation of stochastic length along individual trajectories. These measurements complement ensemble speed limits \cite{Nicholson2020,GarciaPintos2022} by resolving how information-geometric quantities fluctuate between experimental runs. Their quantitative connection to heat, work, and entropy production in the measured process remains to be established and requires additional dynamical information.

Knowing SFI for each single trajectory from an ensemble allow for the classification of the histories according to their dynamical atypicality. Selecting \textit{a posteriori} or by monitoring and actuating by a feedback loop can accelerate the estimation of ensemble quantities \cite{Theodore2025}, thus giving a general tool for treating stochastic processes.

\textit{Data Availability --} The data and source code that support the findings of this article are publicly available in Ref.~\cite{dataset}. 

\section*{acknowledgments}
This work was partially supported by the Brazilian agencies CNPq, CAPES, and FAPERJ. Support from the CAPES-COFECUB collaboration project n° Ph1030/24 is gratefully acknowledged too. P.B.M. acknowledges CNPq grant No.~140264/2026-4. W.A.M.M. acknowledges CNPq grant No.~308560/2022-1. P.V.P. acknowledges Funda\c{c}\~ao de Amparo \`a Pesquisa do Estado do Rio de Janeiro (FAPERJ), Process SEI-260003/000174/2024. P.B.M. and D.S.E. Jr. would like to acknowledge R.L. de Matos Filho for fruitful discussions. P.B.M. would also like to acknowledge M. F. Santos for rising interesting questions, F. Iemini, S. M. D. Queir\'os, L. P. Garc\'ia-Pintos, S. Campbell, and M. Paternostro for all discussions. 


\section*{Use of artificial intelligence}

The authors acknowledge the use of ChatGPT models GPT-$6.1$ Sol and GPT-$5.6$ Luna for setting up some parts of data processing, data filtering and smoothing processes in the code, as well as grammar corrections. We take full responsibility for correctness and exposition.

\bibliography{references_merged}

\clearpage
\newpage
\begin{onecolumngrid}
\phantomsection
\label{sec:sm}
\begin{center}
{\fontsize{12}{12}\selectfont
		\textbf{Supplemental Material for ``Experimental observation of single-trajectory speed limits''\\[5mm]}}
	{\normalsize Gabriel Amaro\,$^{1}$, Marcel Alentejo\,$^{1}$,Pedro B. Melo\,\orcidlink{0000-0002-3726-761X}$^{2}$, Pedro V. Paraguass\'u\,\orcidlink{0000-0003-2334-5688}$^{2}$,\\ Gl\'auber R. S. Ara\'ujo\,\orcidlink{0000-0002-5478-9006}$^{3}$, Welles A. M. Morgado\,\orcidlink{0000-0002-9690-6258}$^{2}$, Diney S. Ether Jr.\,\orcidlink{0000-0001-6047-5022}$^{1}$ \\[1mm]}
	{\small \textit{$^1$Laboratório de Pinças Ópticas H. Moysés Nussenzveig (LPO-HMN),\\ Instituto de Fisica, Universidade Federal do Rio de Janeiro,\\ Caixa Postal 68528, Rio de Janeiro, RJ, 21941-972, Brazil}\\[0.5mm]}
	{\small \textit{$^2$Departamento de F\'isica, Pontif\'icia Universidade Cat\'olica do Rio de Janeiro, 22452-970, Rio de Janeiro, RJ, Brazil}\\[0.5mm]}
    {\small\textit{$^3$Instituto de Biofísica Carlos Chagas Filho, Rio de Janeiro, Rio de Janeiro 21941-901, Brazil}\\[0.5mm]}
\end{center}

\vspace{-0.1cm}
\normalsize
\begin{center}
	\parbox{14cm}{The supplementary material gives the details on the experiment, data analysis, processing, and calculation of trajectories and ensemble quantities, along with the estimation of the stochastic Fisher information methods. See the accompanying Python notebook.}
\end{center}

\setcounter{page}{1}

\setcounter{section}{0}
\setcounter{equation}{0}
\setcounter{figure}{0}
\setcounter{table}{0}

\setcounter{section}{0}
\setcounter{equation}{0}
\setcounter{figure}{0}
\setcounter{table}{0}

\renewcommand{\thesection}{S\arabic{section}}
\renewcommand{\theequation}{S\arabic{equation}}
\renewcommand{\thefigure}{S\arabic{figure}}
\renewcommand{\thetable}{S\arabic{table}}

\end{onecolumngrid}

\begin{twocolumngrid}

\section{Apparatus and calibration}
The optical tweezers is built by a linearly polarized $\lambda=1064\,\mathrm{nm}$ TEM$_{00}$ laser (IPG Photonics YLR-5-1064LP), whose waist $w_{0x}$ and ellipticity $w_y/w_x$ was measured using a Thorlabs BP209IR1 beam profiler. The beam was focused by a Nikon $100\times$ Plan Apo oil-immersion objective with numerical aperture $\mathrm{NA}=1.4$ and immersion-oil refractive index $n_{\mathrm{oil}}=1.518$ attached to a Nikon Eclipse Ti-S microscope. An E-710 digital piezo controller (PI Physik Instrumente) drives the microscope stage translation in the $xy$ sample plane. Particle images are recorded with an EPIX SV643m camera under $470\,\mathrm{nm}$ wavelength LED light (M470L3 Thorlabs) K\"ohler illumination, while the laser power is monitored independently (Thorlabs PM400 power meter and Thorlabs S121C Silicon Power Head). Particle centers are extracted using ImageJ by thresholding the grayscale images and computing the intensity center of mass.

The probes are polystyrene spheres with refractive index $n_s=1.576$ and diameter $2a=(4.34\pm0.14)\,\mu\mathrm{m}$, determined by scanning electron microscopy. They are immersed in water in a chamber formed by a coverslip and a rubber O-ring. After the particle being brought into contact with the coverslip, the objective is displaced by $d_{\mathrm{obj}}=(5.0\pm0.5)\,\mu\mathrm{m}$. The particle-center height $h$ is estimated as
\begin{equation}
 h\simeq a+
 \frac{n_{\mathrm{water}}}{n_{\mathrm{glass}}}
 d_{\mathrm{obj}}.
 \label{eq:height}
\end{equation}
Within the overdamped approximation, the particle position $x(t)$ related to the trap center follows a Langevin dynamics
\begin{equation}
 \begin{aligned}
 \gamma\dot x(t)+k x(t)&=F(t)+\xi(t),\\
 \avg{\xi(t)}&=0,\\
 \avg{\xi(t)\xi(t')}&=
 2\gamma k_{\mathrm B}T\delta(t-t').
 \end{aligned}
 \label{eq:langevin}
\end{equation}
Here, $x(t)$ is measured relative to the trap center, $k$ is the trap stiffness along the driven direction, and $\gamma\equiv\gamma(a,h)$ is the drag coefficient for motion parallel to the coverslip. The thermal force $\xi(t)$ is modeled as Gaussian white noise, $T$ is the bath temperature, and $k_{\mathrm B}$ is Boltzmann's constant. The stage motion generates the force $F(t)$. The corresponding diffusion coefficient and trap relaxation time are $D=k_{\mathrm B}T/\gamma$ and $\tau_k=\gamma/k$. Equation~\eqref{eq:langevin} provides the calibration model; the information-geometric estimation uses the measured position distributions without requiring this equation of motion.

The wall-corrected drag is calculated using the Stokes--Fax\'en expression \cite{Feitosa1991},
\begin{equation}
 \begin{aligned}
 \gamma(a,h)=6\pi\eta a\bigg[
 &1-\frac{9a}{16h}
 +\frac18\left(\frac ah\right)^3\\
 &-\frac{45}{256}\left(\frac ah\right)^4
 -\frac1{16}\left(\frac ah\right)^5
 \bigg]^{-1},
 \end{aligned}
 \label{eq:faxen}
\end{equation}
where $\eta$ is the dynamic viscosity of water, evaluated at $293\,\mathrm K$. The optical-force calibration is also compared with Mie--Debye--spherical-aberration (MDSA) theory \cite{Viana2007}. 

The monitored power at the objective entrance is given by 
$P_0 = \left(88.9\pm 0.2\right)\,\mathrm{mW}$, giving a power at the sample equal to  $P=P_0T_{\mathrm{obj}}=\left(31.1\pm0.9\right)\,\mathrm{mW}$, where $T_{\mathrm{obj}}=(35\pm1)\%$ is the objective transmittance. The transverse stiffness is calibrated by translating the stage with a triangular waveform and balancing the optical restoring force against viscous drag, $k\Delta x=\gamma v$. The reported stage speed is $v=80\,\mu\mathrm{m}\,\mathrm{s}^{-1}$ at $f=1\,\mathrm{Hz}$. For a triangular waveform, this corresponds to a peak-to-peak excursion $A=40\,\mu\mathrm{m}$, since $v=2fA$.

The calibration protocol gives $k/P=(0.57\pm0.03)\, \mathrm{pN}\,\mu\mathrm{m}^{-1}\,\mathrm{mW}^{-1}$ and $k=(18\pm1)\,\mathrm{pN}\,\mu\mathrm{m}^{-1}$, near the MDSA theoretical prediction $k/P=0.50\,\mathrm{pN}\,\mu\mathrm{m}^{-1}\,\mathrm{mW}^{-1}$. During trajectory acquisition, the stage is driven sinusoidally along the polarization direction with amplitude $A=40\,\mu\mathrm{m}$ and frequency $f=1\,\mathrm{Hz}$.


\section{Coordinate processing and temporal resolution}

In order to built one stochastic trajectory, the position records extracted with ImageJ software are processed before the information-geometric analysis. Within each recording, entries with missing position values are removed, and the remaining positions are centered by subtracting their temporal mean. Values outside three sample standard deviations are then replaced by linear interpolation. Missing values at the boundaries are filled using the nearest available value. This procedure replaces individual position values rather than removing complete trajectories. 

To superpose the stochastic trajectories, we first estimate the oscillation period (in frames) from the dominant nonzero positive-frequency component of the discrete Fourier transform. Position maxima are detected using a minimum separation of $0.8$ times this period, rounded down to an integer number of frames, and a minimum prominence of $2$ pixels. Segments spanning one estimated period (likewise rounded down to an integer number of frames) are extracted starting at each maximum, provided that sufficient subsequent samples are available. Finally, each segment is recentered by subtracting its own temporal mean, and its relative frame index is shifted to start at zero.

Images are recorded in 8-bit grayscale at $\nu_{s}=198~{\rm fps}$, giving a sample interval of $\Delta t_{s}=1/\nu_{s}= 5\,\mathrm{ms}$, and the recorded times are given by $t=n\Delta t_{s}$, $n\in\mathbb{N}^{\ast}$. The analysed stochastic trajectories contain frames $0$--$198$ and span approximately one second. The image of a calibrated micrometer ruler gives the conversion $10.742~{\rm pxl}/{\rm \mu m}$.

\section{Empirical and Gaussian SFI probability density estimations, $\chi^2$ fit, and FI estimation}
At each recorded time, the positions from all $N = 9797$ trajectories are grouped into $501$ spatial bins of width $\Delta x \simeq 3\,\mathrm{nm}$. To choose the Gaussian smoothing width via Silverman's rule of thumb, we compute at each time the smaller of two scale estimates: the sample standard deviation and the interquartile range (the difference between the 75th and 25th percentiles) divided by $1.349$, which equals the standard deviation for a Gaussian distribution. The median of this robust scale estimate over all recorded times is approximately $49\,\mathrm{nm}$, yielding a smoothing bandwidth $b_0 = 0.9\,(49\,\mathrm{nm})\,N^{-1/5} \approx 7~\mathrm{nm}$. Each spatial histogram is then smoothed by convolution with a one-dimensional Gaussian kernel of standard deviation $b_0$ and normalized to unit area. The same fixed smoothing width $b_0$ is used at all times. The result is a smooth, empirical estimate of the probability density $p(x,t)$ evaluated at the 501 spatial bin centers for each recorded time $t$.

Before taking logarithms, the probability density is bounded below by $10^{-12}$ times its maximum value at each time to avoid numerical singularities. Its logarithm is then smoothed in time using an 11-frame, third-order Savitzky--Golay filter (spanning $\approx 50.5\,\mathrm{ms}$) to obtain the smoothed log-density $g_n(x)$ at each discrete time $t_n$. At interior time points, the logarithmic time derivative at fixed position is computed using second-order central finite differences,
\begin{equation}
\left.\partial_t \ln p(x,t)\right|_{t=t_n}
\simeq
\frac{g_{n+1}(x) - g_{n-1}(x)}{2\Delta t_s}\,,
\end{equation}
where $\Delta t_s$ is the sampling interval, while second-order one-sided differences are used at the record boundaries. Linear interpolation in position then evaluates this derivative at the measured particle positions, and its square gives the reconstructed SFI. To suppress tail artifacts, evaluation is restricted to positions lying within the interpolation grid where the estimated density is at least $10^{-7}$ of its maximum at that time. All temporal derivatives and integrals are evaluated directly in seconds.

The Gaussian estimation uses the mean $\mu(t)$ and standard deviation $\sigma(t)$ estimated from all available trajectories at each recorded time. Both are smoothed with the same temporal filter before their time derivatives are calculated. For the Gaussian position density $p_{\mathrm G}(x,t)$, the logarithmic time derivative takes the form
\begin{align}
 &\partial_t\ln p_{\mathrm G}(x,t) = \frac{\dot{\mu}(t)}{\sigma(t)}z(t) + \frac{\dot{\sigma}(t)}{\sigma(t)}\left(z^2(t) - 1\right),\nonumber\\
 &z(t)\equiv\frac{x-\mu(t)}{\sigma(t)}.
 \label{eq:gaussian_score}
\end{align}
Its square gives the Gaussian SFI, evaluated at the same measured positions as the empirical values. This construction specifies the position distributions without imposing Gaussian temporal dynamics.
For an ideal Gaussian density translating at constant speed with fixed width, Fisher information $\mathcal I^{\mathrm G}(t)=(\dot\mu/\sigma)^2$ is constant and the bound tightness (\ref{eq:ensemble}), equals $R=1$. Nevertheless, the SFI along an individual Brownian trajectory $x_{i}(t)$, $\iota^{\mathrm{G}}_{x_{i}}(t)=\left[\dot\mu/\sigma^{2}\right]^{2}\left[x_{i}(t)-\mu(t)\right]^{2}$, can fluctuate. Constant ensemble information speed therefore remains compatible with nonuniform accumulation of stochastic length along individual trajectories.


The orange dash-dotted curve in Fig.~2(a) of the main text is a maximum-likelihood fit of the Gaussian SFI values to
\begin{equation}
p_{\mathrm{fit}}(\iota_x; t) = \sqrt{\frac{\Lambda_{\mathrm{fit}}(t)}{2\pi\iota_x}}\, \exp\!\left[-\frac{\Lambda_{\mathrm{fit}}(t)\iota_x}{2}\right], \qquad \iota_x > 0\,,
\label{eq:chi2distribution}
\end{equation}
where $\Lambda_{\mathrm{fit}} = 1/\mathcal{I}_{\mathrm{data}}$ is the fit parameter and $\mathcal{I}_{\mathrm{data}}$ is the Fisher information at $t = 0.25\,\mathrm{s}$. Reported uncertainties in the main text correspond to one standard deviation estimated by bootstrapping, where complete trajectories are resampled with replacement and the corresponding SFI is recalculated for each resample (see section below). Under maximum-likelihood estimation, maximizing the log-likelihood of Eq.~\eqref{eq:chi2distribution} with respect to $\Lambda_{\mathrm{fit}}$ yields
\begin{equation}
\Lambda_{\mathrm{fit}}(t) = \left[\frac{1}{N}\sum_{i=1}^N \iota_{x_i}^{\mathrm{G}}(t)\right]^{-1}\,,
\end{equation}
so that the mean of the fitted distribution, $1/\Lambda_{\mathrm{fit}}(t)$, equals the sample average of the Gaussian SFI by construction. The fit therefore characterizes the fluctuations of the Gaussian SFI around its mean, whereas the FI curves in Fig.~2(b) of the main text are computed directly from empirical trajectory averages, $\mathcal{I}(t) = \frac{1}{N}\sum_{i=1}^N \iota_{x_i}(t)$, where $N = 9797$ is the number of trajectories.

Introducing the dimensionless variable $u \equiv \Lambda_{\mathrm{fit}}(t)\iota_x$ (with $u > 0$), the probability density in Eq.~\eqref{eq:chi2distribution} becomes
\begin{align}
p(u) &= \frac{1}{\sqrt{2\pi u}}\,e^{-u/2} \nonumber\\
&= \frac{1}{2^{1/2}\Gamma(1/2)}\,u^{(1/2)-1}\,e^{-u/2} \nonumber\\
&= f(u;1)\,,
\label{eq:pu}
\end{align}
where $f(u;1)$ is a $\chi^{2}$ distribution with one degree of freedom~\cite{Abramo64}.

\section{Bootstrap uncertainties and confidence bands}
To quantify finite-sample statistical uncertainties without assuming a parametric form for the underlying data distribution, we use nonparametric bootstrapping \cite{Efron1979,Efron1993}. Starting from an ensemble of $N$ complete trajectories, a single bootstrap resample is formed by drawing $N$ trajectories randomly with replacement from the original dataset (so some realizations appear multiple times while others are omitted). The estimator of interest, $\hat{\theta}$, is then evaluated on this resample to yield a bootstrap replicate $\hat{\theta}^{*}$. Repeating the procedure $B$ times generates an empirical bootstrap distribution $\{\hat{\theta}^{*(1)}, \dots, \hat{\theta}^{*(B)}\}$, from which standard errors or confidence intervals are extracted directly. Because resampling is performed over complete trajectories rather than individual time frames, this procedure treats trajectories as independent sampling units while preserving temporal correlations within each realization. We apply this method in two ways:

(i) Fisher information curves and $\chi^2$ fit ($B = 1000$):
For the FI curves in Fig.~2(b) of the main text, we generate $B = 1000$ bootstrap resamples of complete trajectories. In each resample, we reconstruct the empirical position density, re-estimate the Gaussian mean and variance, recalculate both the empirical and Gaussian SFI estimates, and average them over the sampled trajectories while holding the position grid, spatial bandwidth, and temporal smoothing settings fixed. Error bars represent one standard deviation of the resulting bootstrap estimates at each time. Because the maximum-likelihood fitted mean $1/\Lambda_{\mathrm{fit}} = \mathcal{I}_{\mathrm{data}}$ equals the sample average of the Gaussian SFI by construction, its uncertainty is obtained directly from the same procedure.

(ii) Confidence bands for $p(R_i)$ ($B = 500$):
For the empirical probability density $p(R_i)$ in Fig.~\ref{fig:speed-limits}(b) of the main text, we separately generate $B = 500$ bootstrap resamples of complete trajectories in a given time window ($W_1$ or $W_2$) and collect their previously computed single-trajectory bound tightnesses $\{R_1, \dots, R_N\}$, holding the underlying SFI reconstruction fixed. In each resample, we recompute the histogram estimate of $p(R_i)$ using the same bin edges as for the original dataset. In each bin, the lower and upper edges of the shaded band correspond to the 2.5th and 97.5th percentiles of the $500$ resampled density values, respectively, giving pointwise 95\% confidence bands that quantify sampling variation in $p(R_i)$ for fixed estimated SFI.

In both applications, the quoted bootstrap intervals do not account for reconstruction bias, experimental resolution, or potential correlations between cycles extracted from the same recording.

\section{Robustness and sensitivity to SFI reconstruction}
Whereas bootstrapping quantifies finite-sample statistical uncertainty for fixed analysis settings, we also assess sensitivity to the numerical SFI reconstruction parameters introduced above---namely, the spatial Gaussian smoothing bandwidth ($b_0 \simeq 7\,\mathrm{nm}$) and the temporal Savitzky--Golay smoothing window ($11$ frames). Specifically, we vary the spatial bandwidth over $b/b_0 = 0.7,\,1.0,\,1.4$ and the temporal smoothing window over $7$, $11$, and $21$ frames. Every reconstruction uses all available positions, and comparisons of the thermodynamic action $\mathcal{J}$ are performed over the same set of complete trajectories across all settings. Across these parameter choices, the summed thermodynamic action over the two analysis windows, $\mathcal{J}_{W_1} + \mathcal{J}_{W_2}$, ranges from $0.938$ to $1.088$ times its default value (obtained at $b/b_0 = 1.0$ with an $11$-frame window). This test quantifies the sensitivity of the integrated action to smoothing choices, though it does not by itself establish the accuracy of the reconstructed SFI or the robustness of the full tightness distributions.

To check for potential in-sample bias from evaluating the SFI on the same trajectories used to estimate $p(x,t)$, we also compare all-data reconstructions with five-group cross-fitted reconstructions on a common set of supported positions and trajectories, where each group is evaluated using a density reconstruction obtained from the remaining four groups. This check assesses sensitivity to sample splitting, while the main-text results use the all-data reconstruction throughout.

Finally, density reconstruction, temporal differentiation, and trajectory pre-processing can all affect the measured information speed. Although a uniform multiplicative rescaling of the information speed leaves $R_i$ unchanged, modifications to its temporal profile can alter the bound tightness. Reconstruction sensitivity and physical measurement resolution must therefore be assessed separately from the algebraic satisfaction of the speed limits.



\section{Stochastic length, stochastic action, and ensemble quantities}
The information speed $v_i$ has units of $\mathrm{s}^{-1}$, while $\iota_{x_i}$ and $\mathcal{I}$ have units of $\mathrm{s}^{-2}$. Consequently, the lengths $\ell_i$ and $\mathcal{L}$ are dimensionless, the actions $j_i$ and $\mathcal{J}$ have units of $\mathrm{s}^{-1}$, and $\ell_i^2/j_i$, $\mathcal{L}^2/\mathcal{J}$, and $\tau$ all have units of $\mathrm{s}$. Stochastic length, stochastic action, and the corresponding ensemble quantities are evaluated using identical trapezoidal integration weights and the same set of complete trajectories throughout each analysis window, ensuring that the discrete Cauchy--Schwarz inequalities $R_i \le 1$ and $R \le 1$ are preserved numerically. The dimensionless ensemble bound tightness is given by $R = 0.99 \pm \text{0.01}$ for both $W_1$ and $W_2$, where the uncertainty is calculated by drawing $9797$ trajectories with replacement from the full dataset and calculating $R$ for both Gaussian and empirical estimations of $\iota_x$. We then repeat this process $1000$ times and use the standard deviation of the resulting $R$ values as the statistical uncertainty.





\section{Contribution of individual trajectories to the thermodynamic action}
For a fixed population of $N$ complete trajectories over a time window $[t_0, t_0+\tau]$, non-negativity of the SFI ($\iota_{x_i}(t) \ge 0$) allows us to interchange the time integral and the ensemble average,
\begin{align}
\mathcal{J} &= \int_{t_0}^{t_0+\tau} \mathcal{I}(t)\,dt
= \int_{t_0}^{t_0+\tau} \left\langle \iota_{x_i}(t) \right\rangle dt \nonumber\\
&= \left\langle \int_{t_0}^{t_0+\tau} \iota_{x_i}(t)\,dt \right\rangle
= \langle j_i \rangle\,.
\label{eq:Javg}
\end{align}
Empirically, with $\mathcal{I}(t) = \frac{1}{N}\sum_{i=1}^{N}\iota_{x_i}(t)$, linearity of integration gives the thermodynamic action as the sample average of the single-trajectory stochastic actions, $\mathcal{J} = \frac{1}{N}\sum_{i=1}^{N} j_i$. To quantify how unequally individual realizations contribute to $\mathcal{J}$ in Fig.~\ref{fig:speed-limits}(e) of the main text, we sort the single-trajectory actions in ascending order, $j_{(1)} \le j_{(2)} \le \dots \le j_{(N)}$, and evaluate the cumulative contribution $\frac{1}{N}\sum_{k=1}^{m} j_{(k)}$ as a function of the fraction of included trajectories $m/N$. Because the distribution of $j_i$ is strongly right-skewed, this curve remains well below $\mathcal{J}$ until the largest-$j_i$ realizations are included: the top 1\% of trajectories account for 11.9\% and 11.0\% of $\mathcal{J}$ in $W_1$ and $W_2$, respectively, demonstrating that rare, dynamically atypical realizations carry a disproportionate share of the ensemble thermodynamic action.

\end{twocolumngrid}
\end{document}